\documentclass[10pt,aps,prd,nofootinbib,superscriptaddress,tightenlines,twocolumn,floatfix]{revtex4-2}
\usepackage{amssymb,amsmath,bm}
\usepackage[colorlinks,allcolors=blue]{hyperref}
\usepackage{graphicx}
\usepackage{dcolumn}
\usepackage{xcolor}
\usepackage{orcidlink}
\graphicspath{{figures/}{./}}
\newcommand{\safeincludegraphics}[2][]{\IfFileExists{#2}{\includegraphics[#1]{#2}}{\IfFileExists{figures/#2}{\includegraphics[#1]{figures/#2}}{\PackageWarningNoLine{manuscript}{Missing figure: #2}\fbox{\parbox[c][35mm][c]{0.85\linewidth}{\centering Figure file missing\\[4pt]\texttt{\detokenize{#2}}}}}}}
\newcommand{\hd}[1]{\boldsymbol{#1}}
\newcommand{\dd}{\mathrm{d}}
\newcommand{\hw}{\hat\omega}
\newcommand{\RGU}{Physics Department, College of Education, University of Sulaimani, Sulaimani 46001, Kurdistan Region, Iraq}
\newcommand{\DU}{School of Physics, Damghan University, P.O. Box 3671641167, Damghan, Iran}
\newcommand{\KU}{Center for Theoretical Physics, Khazar University, 41 Mehseti Street, Baku, AZ1096, Azerbaijan}
\newcommand{\EMU}{Physics Department, Eastern Mediterranean University, Famagusta 99628, North Cyprus via Mersin 10, Turkey}

\begin{document}

\title{From subtracted Kerr to Kerr: Singular spectral flow, photon-sphere modes, and exceptional points}

\author{Aram Bahroz Brzo\orcidlink{0000-0002-1257-9377}}
\email[Email-corresponding author: ]{aram.brzo@univsul.edu.iq}
\affiliation{\RGU}
\author{Behnam Pourhassan\orcidlink{0000-0003-1338-7083}}
\email[Email: ]{b.pourhassan@du.ac.ir}
\affiliation{\DU}
\affiliation{\KU}
\author{\.{I}zzet Sakall{\i}\orcidlink{0000-0001-7827-9476}}
\email[Email: ]{izzet.sakalli@emu.edu.tr}
\affiliation{\EMU}
\author{Saeed Noori Gashti\orcidlink{0000-0001-7844-2640}}
\email[Email: ]{sn.gashti@du.ac.ir}
\affiliation{\DU}
\affiliation{\KU}

\begin{abstract}
Subtracted Kerr geometry has an exactly solvable scalar quasinormal spectrum, while the Kerr spectrum is known only numerically. We join the two by a one-parameter family of stationary metrics that interpolates linearly between the warp factors and keeps the massless Klein-Gordon equation separable throughout. The aim is to follow each exact mode to Kerr and to decide which Kerr overtones descend from the conformal spectrum. The deformation is singular at the subtracted end, where spatial infinity turns from a regular into an irregular singular point. A matched expansion gives the frequency shift in closed form as a local term linear in the deformation parameter plus a boundary term with a half-integer power and a logarithmic correction fixed by the Coulomb tail; continued-fraction data confirm both coefficients. The new result is a two-family structure. The right-moving subtracted modes flow to Kerr overtones, never to the fundamental mode, and the least damped Kerr modes belong to a photon-sphere family whose frequencies diverge with a universal one-sixth power law at the subtracted end. The assignment of overtone numbers changes with the spin through exceptional points, isolated double roots in the plane of spin and deformation parameter, which we locate for the leading multipoles and verify by their square-root branching.
\end{abstract}

\maketitle

\section{Introduction}\label{isec1}

Quasinormal modes (QNMs) are the damped resonances of a black hole. Their complex frequencies follow from an ingoing condition at the event horizon and an outgoing condition at infinity \cite{Vishveshwara:1970zz,Berti:2009kk,Konoplya:2011qq,Sakalli:2022xrb}, and they organize the ringdown stage of a merger signal \cite{Berti:2025hly}. For Kerr the perturbation equations separate \cite{Teukolsky:1972my,Teukolsky:1973ha}, but the radial problem is of confluent Heun type and its resonances are computed numerically, most often with the continued-fraction method of Leaver \cite{Leaver:1985ax,Leaver:1986vnb}. Gauge-theory, isomonodromic and conformal-block formulations give analytic control of the connection problem \cite{Aminov:2020yma,Bonelli:2021uvf,daCunha:2020ccb,Minucci:2024pxa}, and resummed expansions extend the reach of series solutions \cite{Hu:2026resumming}, yet no closed formula for the Kerr frequencies is available.

Subtracted geometry is the exception. Replacing the warp factor of a rotating black hole by one that grows more slowly at large radius leaves the horizon data untouched and promotes the hidden conformal symmetry of the low-frequency wave equation \cite{Castro:2010fd} to an exact symmetry of the massless scalar operator \cite{Cvetic:2011hp,Cvetic:2012tr,Cvetic:2012ge,Virmani:2012kw}. The same near-zone structure underlies the Love symmetry of black-hole tidal response \cite{Charalambous:2022rre} and the conformal descriptions of wider families of rotating solutions \cite{Perry:2024cft}. The price is paid at infinity: the subtracted geometry is asymptotically conical instead of flat \cite{Cvetic:2014mxa,An:2016fzw}. Its scalar radial equation is hypergeometric, and the QNM spectrum is known exactly \cite{Cvetic:2013lba,Cvetic:2014gla,Cvetic:2025wvx}. Related effective geometries and their relation to Kerr have been examined in supergravity \cite{Cvetic:2024fdw}, and analytic scalar resonances are also available for rotating linear dilaton black holes, another family that is not asymptotically flat \cite{Sakalli:2014wja}.

This raises a concrete question. If the conical asymptotics is gradually replaced by the flat asymptotics of Kerr, where does each exact subtracted frequency go, and which part of the Kerr spectrum does the conformal tower account for? The question has two sides. The first is perturbative. The two warp factors differ by a term that grows as the fourth power of the radius, so the deformation is not small in any operator sense, and QNM frequencies are known to react strongly to changes in the far region of the effective potential \cite{Nollert:1996rf,Jaramillo:2020tuu,Cheung:2021bol,Destounis:2021lum,Cardoso:2024mrw,Cai:2025irl}. Standard first-order formulas for frequency shifts \cite{Leung:1999iq,Hatsuda:2023geo} and their formulations through bilinear products of mode functions \cite{Green:2022htq,London:2023aeo,Minucci:2026bil,Arnaudo:2025bqm} assume that the boundary conditions stay fixed. Here the outgoing condition itself changes character at the subtracted end, and the first-order integral of the perturbing operator diverges.

The second side is global. A branch of the spectrum that is followed continuously through a family of operators need not keep its place in the damping-ordered list of modes. Two branches can approach each other, repel, or coalesce at an exceptional point, where both the eigenvalues and the eigenfunctions of a non-Hermitian problem merge. Such points and the avoided crossings around them have recently been identified in black-hole spectra with two or more parameters: for massive scalar fields on Kerr \cite{Cavalcante:2024kmz}, in Kerr-Newman \cite{Dias:2022oqm,Davey:2023fin}, near the algebraically special frequencies of Kerr \cite{Kubota:2026psk}, and in models designed to isolate the mechanism \cite{Motohashi:2024fwt,Yang:2025dbp,Macedo:2025ext,Nakamoto:2026exl,Cao:2026elp}. They matter for spectroscopy because the excitation factors of the two modes grow and nearly cancel in their vicinity \cite{Lo:2025njp,Kubota:2026bench,Imafuku:2026dac}. An interpolation between subtracted Kerr and Kerr has two real parameters, the spin and the deformation parameter, which is exactly the number needed for exceptional points to occur at isolated real values.

In this paper we construct such an interpolation and analyze it from both sides. The construction rests on an exact factorization of the difference of the two warp factors, which keeps the massless scalar equation separable for every value of the deformation parameter $\lambda\in[0,1]$. Near $\lambda=0$ we develop a matched asymptotic expansion in $\epsilon=\sqrt{\lambda}$ \cite{Bender:1978}. It separates the frequency shift into a local term of order $\lambda$, generated by the change of the radial operator, and a boundary term of order $\lambda^{l+1/2}$, generated by the appearance of the outgoing wave zone. Both coefficients are obtained in closed form for the two subtracted families and any overtone number, and the boundary term carries a logarithmic factor fixed by the Coulomb tail of the far-zone equation. We test these formulas against a continued-fraction solver and then follow the modes over the full interval.

The numerical continuation reveals a structure that the perturbative analysis cannot see. The co-rotating subtracted modes of the right-moving family reach Kerr overtones, with an offset in overtone number that depends on the spin. The Kerr modes below that offset, including the fundamental mode, do not connect to the subtracted spectrum at all. Followed backward, their frequencies grow as $\lambda^{-1/6}$, and we show that they are the resonances of a photon sphere that exists only for $\lambda>0$ and recedes to infinity in the subtracted limit, in the spirit of the photon rings of warped throat geometries \cite{Kapec:2023ruw}. The two families are reminiscent of the damped and zero-damped modes of rapidly rotating Kerr black holes \cite{Casals:2019vdb,Yang:2023nes}. The offset between them changes by one unit at exceptional points, which we locate in the plane of spin and deformation parameter.

Previous work has either solved the subtracted problem exactly or treated Kerr numerically; the continuous passage between the two, the singular nature of its starting point, and the fate of the Kerr fundamental mode along it have not been examined. Section~\ref{isec2} defines the family and derives the separated equations. Section~\ref{isec3} presents the matched expansion and the closed-form coefficients. Section~\ref{isec4} describes the numerical method, its benchmarks, and the tests of the analytic formulas. Section~\ref{isec5} follows the modes to Kerr and analyzes the photon-sphere family, Sec.~\ref{isec6} locates the exceptional points, and Sec.~\ref{isec7} separates the universal from the family-dependent content. Conclusions are given in Sec.~\ref{isec8}. We use units $G=c=1$, the signature $(-,+,+,+)$, and the time dependence $e^{-i\omega t}$.

\section{Interpolating family and separated equations}\label{isec2}

Both endpoints can be written in a common form in which a single function, the warp factor $\Delta$, carries the difference between them. In Boyer-Lindquist-type coordinates $(t,r,\theta,\phi)$, and in the uncharged sector of the general subtracted family \cite{Cvetic:2012ge,Cvetic:2025wvx},
\begin{equation}
\dd s^{2}=-\frac{G}{\sqrt{\Delta}}\,(\dd t+\mathcal A)^{2}+\sqrt{\Delta}\left(\frac{\dd r^{2}}{X}+\dd\theta^{2}+\frac{X}{G}\sin^{2}\theta\,\dd\phi^{2}\right),
\label{eq:ansatz}
\end{equation}
with
\begin{align}
\Sigma&=r^{2}+a^{2}\cos^{2}\theta,\qquad G=\Sigma-2mr,\nonumber\\
X&=r^{2}-2mr+a^{2},\qquad \mathcal A=\frac{2mar\sin^{2}\theta}{G}\,\dd\phi .
\label{eq:GXA}
\end{align}
Kerr and subtracted Kerr correspond to
\begin{equation}
\Delta_{\rm K}=\Sigma^{2},\qquad \Delta_{\rm sub}=4m^{2}\left(2mr-a^{2}\cos^{2}\theta\right).
\label{eq:Deltas}
\end{equation}
For $m>|a|$ the horizons are the roots $r_\pm=m\pm\sqrt{m^2-a^2}$ of $X$. The warp factor enters neither $g^{rr}$ nor the one-form $\mathcal A$, so the horizon and ergosurface positions, the surface gravities $\kappa_\pm=(r_\pm-r_\mp)/(4mr_\pm)$ and the angular velocities $\Omega_\pm=a/(2mr_\pm)$ are the same for every $\Delta$ \cite{Cvetic:2012ge}. The global charges differ: $m$ is the ADM mass only at the Kerr end, while the mass of the conical geometry follows from its own variational principle \cite{Cvetic:2014mxa,An:2016fzw}.

The two warp factors obey the exact identity
\begin{equation}
\Delta_{\rm K}-\Delta_{\rm sub}=G\,\mathcal Q,\qquad
\mathcal Q=r^{2}+2mr+4m^{2}+a^{2}\cos^{2}\theta ,
\label{eq:Q}
\end{equation}
proved in Appendix~\ref{app:algebra}. The function $\mathcal Q$ is a sum of a radial and an angular piece, and the prefactor $G$ is exactly what cancels the $1/G$ in the scalar operator. We therefore define
\begin{equation}
\Delta_\lambda=(1-\lambda)\Delta_{\rm sub}+\lambda\Delta_{\rm K}=\Delta_{\rm sub}+\lambda\,G\,\mathcal Q,\qquad 0\le\lambda\le1,
\label{eq:Dlam}
\end{equation}
and obtain the metric $g_{\mu\nu}(\lambda)$ by inserting $\Delta_\lambda$ in Eq.~\eqref{eq:ansatz}. In the exterior $2mr-a^2\cos^2\theta\geq r_+^2>0$, so $\Delta_\lambda$ is positive and the metric is smooth in $\lambda$ at each fixed point. Interpolations generated by solution-generating techniques exist within STU supergravity \cite{Virmani:2012kw}; the family \eqref{eq:Dlam} is chosen for a different reason, namely that it is linear in the warp factor and separable. We do not claim that the metrics with $0<\lambda<1$ solve a common set of field equations. They are auxiliary backgrounds for a spectral problem, and $\lambda$ is a deformation parameter, not a charge.

Consider a neutral, massless, minimally coupled scalar field $\Phi=e^{-i\omega t+ik\phi}R(r)S(\theta)$. With $\sqrt{-g}=\sqrt{\Delta_\lambda}\sin\theta$ and Eq.~\eqref{eq:Q}, the wave operator splits exactly (Appendix~\ref{app:algebra}). The angular equation is
\begin{equation}
\frac1{\sin\theta}\frac{\dd}{\dd\theta}\left(\sin\theta\frac{\dd S}{\dd\theta}\right)+\left[\zeta\cos^2\theta-\frac{k^2}{\sin^2\theta}+\Lambda_{lk}\right]S=0,
\label{eq:ang}
\end{equation}
with $\zeta=\lambda a^2\omega^2$. It is the scalar spheroidal equation with oblateness $\zeta$, so $\Lambda_{lk}=l(l+1)$ at the subtracted end and \cite{Berti:2005gp}
\begin{equation}
\Lambda_{lk}=l(l+1)-\mathcal C_{lk}\,\zeta+\mathcal O(\zeta^2),\quad
\mathcal C_{lk}=\frac{2l(l+1)-2k^2-1}{(2l-1)(2l+3)} .
\label{eq:Clk}
\end{equation}
The radial equation reads
\begin{align}
&\frac{\dd}{\dd r}\left(X\frac{\dd R}{\dd r}\right)+\left[\frac{K_+^2}{(r_+-r_-)(r-r_+)}-\frac{K_-^2}{(r_+-r_-)(r-r_-)}\right.\nonumber\\
&\qquad\left.+\,\lambda\omega^2\left(r^2+2mr+4m^2\right)-\Lambda_{lk}\right]R=0,
\label{eq:radial}
\end{align}
where $K_\pm=2mr_\pm(\omega-k\Omega_\pm)$. The pole structure at the two horizons does not depend on $\lambda$. The deformation enters through a polynomial term and through the angular eigenvalue only. Near the outer horizon $R\sim(r-r_+)^{\pm i\sigma_+}$ with $\sigma_\pm=K_\pm/(r_+-r_-)$, and the ingoing solution is the branch with the lower sign.

The behavior at infinity is where the two ends differ. At $\lambda=0$ the independent solutions behave as $r^{l}$ and $r^{-l-1}$, and infinity is a regular singular point. For any $\lambda>0$ one finds instead
\begin{equation}
R\sim r^{-1+2im\epsilon\omega}\,e^{\pm i\epsilon\omega r},\qquad\epsilon=\sqrt\lambda,
\label{eq:Rinf}
\end{equation}
so infinity is an irregular singular point and the outgoing condition selects the upper sign. The metric tends to $-\lambda^{-1/2}\dd t^2+\lambda^{1/2}(\dd r^2+r^2\dd\Omega^2)$ at large radius, which is flat in the rescaled coordinates $T=\lambda^{-1/4}t$ and $\varrho=\lambda^{1/4}r$. A frequency measured with the asymptotically normalized time is therefore $\lambda^{1/4}\omega$, and it coincides with $\omega$ at the Kerr end. All frequencies quoted below are conjugate to the Killing time $t$, the only time common to the whole family.

\begin{figure*}[t]
\centering
\safeincludegraphics[width=0.92\textwidth]{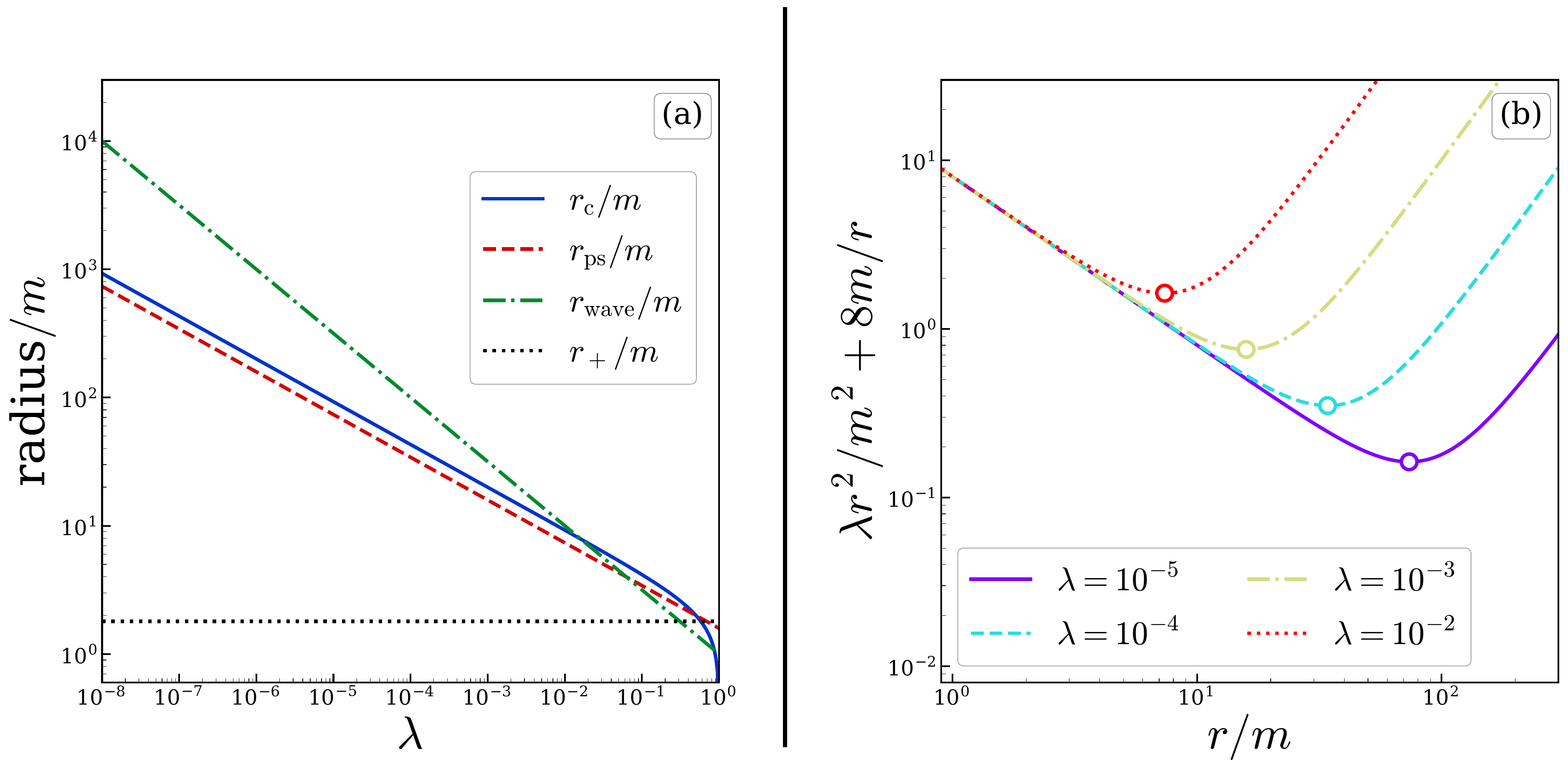}
\caption{(a) Radial scales of the interpolating family against $\lambda$: the crossover radius $r_{\rm c}$ where the two terms of $\Delta_\lambda$ are equal, the photon-sphere radius $r_{\rm ps}$ of Eq.~\eqref{eq:rps}, and the wave scale $r_{\rm wave}$ for $|m\omega|=1$. The dotted line is the outer horizon for $a/m=0.6$. The three outer scales separate as $\lambda\to0$. (b) Large-radius form $\lambda r^2/m^2+8m/r$ of the function $\Delta_\lambda/(m^2r^2)$ that multiplies $\omega^2$ in the radial equation, for four values of $\lambda$. Open circles mark its minimum, which is the photon sphere; the minimum moves outward and becomes shallower as $\lambda$ decreases.}
\label{fig:scales}
\end{figure*}

Three length scales control the small-$\lambda$ regime, shown in Fig.~\ref{fig:scales}(a). The two terms of $\Delta_\lambda$ are comparable at the crossover radius
\begin{equation}
r_{\rm c}=2m\left(\frac{1-\lambda}{\lambda}\right)^{1/3}\simeq 2m\,\lambda^{-1/3},
\label{eq:rc}
\end{equation}
the outgoing wave accumulates a phase of order one at $r_{\rm wave}\sim(\epsilon|\omega|)^{-1}$, and their ratio $r_{\rm c}/r_{\rm wave}\simeq2m|\omega|\lambda^{1/6}$ tends to zero. Between the two radii the background is already Kerr-like while the wave has not yet started to oscillate. This window is what makes a matched expansion possible. It also shows why the limits do not commute: the ratio $\lambda\Delta_{\rm K}/[(1-\lambda)\Delta_{\rm sub}]$ vanishes if $\lambda\to0$ is taken first and diverges if $r\to\infty$ is taken first, so the metric converges to the subtracted one pointwise but not uniformly in $r$. The third scale, the photon-sphere radius $r_{\rm ps}$, is of the same order as $r_{\rm c}$ and is discussed in Sec.~\ref{isec5}.

\section{Matched expansion and closed-form coefficients}\label{isec3}

The exact spectrum at $\lambda=0$ is the starting point. In the variable $z=(r-r_+)/(r-r_-)$, which sends the outer horizon, infinity and the inner horizon to $0$, $1$ and $\infty$, the substitution $R=z^{-i\sigma_+}(1-z)^{l+1}F(z)$ turns Eq.~\eqref{eq:radial} at $\lambda=0$ into the Gauss equation with parameters
\begin{align}
\alpha_L&=l+1-2im\omega,\qquad \alpha_R=l+1-i\,\frac{4m^2\omega-2ak}{r_+-r_-},\nonumber\\
\gamma&=1-2i\sigma_+ .
\label{eq:hyp}
\end{align}
The ingoing solution is $R_{\rm in}=z^{-i\sigma_+}(1-z)^{l+1}{}_2F_1(\alpha_L,\alpha_R;\gamma;z)$, and the coefficient of its growing part $r^{l}$ at infinity is proportional to $1/[\Gamma(\alpha_L)\Gamma(\alpha_R)]$. It vanishes for $\alpha_L=-n$ or $\alpha_R=-n$ with $n=0,1,2,\ldots$, which gives the two families \cite{Cvetic:2013lba,Cvetic:2025wvx}
\begin{align}
\omega^{(0)}_{L}&=-\frac{i}{2m}(n+l+1),\label{eq:wL}\\
\omega^{(0)}_{R}&=\frac{r_+}{m}\left[k\,\Omega_+-i\,\kappa_+(n+l+1)\right].\label{eq:wR}
\end{align}
The $L$ family is purely damped and independent of $k$. The $R$ family has the real part $ak/(2m^2)$, and its damping is proportional to the surface gravity. As $a\to m$ it approaches the superradiant threshold $k\Omega_+$ with vanishing damping, in the same manner as the zero-damped modes of near-extremal Kerr \cite{Casals:2019vdb,Yang:2023nes}. At zero spin the two families coincide.

For $\lambda>0$ we set $x=r/m$, $\bar a=a/m$, $\hw=m\omega$ and $\chi=(r_+-r_-)/m$. In the near zone, at fixed $x$, the ingoing solution has a regular expansion $R_{\rm N}=R_0+\epsilon^2R_2+\cdots$ in which $R_0$ is the hypergeometric solution. At large $x$ it takes the form
\begin{equation}
R_{\rm N}\simeq\mathcal A_{\rm N}\,x^{-l-1}+\mathcal B_{\rm N}\,x^{l},\qquad \mathcal B_{\rm N}=\beta_\omega\,\delta\omega+\epsilon^2\beta_2+\cdots,
\label{eq:near}
\end{equation}
where $\mathcal B_{\rm N}$ vanishes at a subtracted frequency $\omega_0$ and $\beta_\omega=\partial_\omega\mathcal B_{\rm N}$ there. In the far zone, at fixed $\rho=\epsilon x$, Eq.~\eqref{eq:radial} becomes at leading order the spherical Bessel equation, and the outgoing solution is the Hankel function $h_l^{(1)}(\hw\rho)$. Its small-argument form contains both powers, with the ratio of the $x^{l}$ to the $x^{-l-1}$ coefficient equal to
\begin{equation}
\mathcal R_l=\frac{i\,(\epsilon\hw)^{2l+1}}{(2l-1)!!\,(2l+1)!!}\left[1+4i\,\epsilon\hw\ln\epsilon+\mathcal O(\epsilon)\right].
\label{eq:Rout}
\end{equation}
The logarithm comes from the first correction to the far-zone equation. The combination of the polynomial term in Eq.~\eqref{eq:radial} with the factor $X$ produces a Coulomb term, the far-zone equation becomes a Coulomb wave equation with Sommerfeld parameter $-2\epsilon\hw$, and the irregular Coulomb function carries a logarithm multiplying the regular one. Appendix~\ref{app:far} gives the derivation and shows that the coefficient $4i\hw$ is the same for every $l$ and is insensitive to the short-range terms of the potential.

The two expansions overlap for $1\ll x\ll\epsilon^{-1}$, and equating the ratios $\mathcal B_{\rm N}/\mathcal A_{\rm N}=\mathcal R_l$ yields
\begin{equation}
\delta\omega=-\epsilon^2\frac{\beta_2}{\beta_\omega}+\frac{\mathcal A_{\rm N}}{\beta_\omega}\,\mathcal R_l+\cdots .
\label{eq:matched}
\end{equation}
The first term is local: it is produced by the change of the radial operator at finite radius. The second term exists only because an outgoing wave zone has opened at infinity. Its power $\epsilon^{2l+1}$ is the familiar centrifugal barrier factor, and it is not analytic in $\lambda$. For $l\geq1$ the local term dominates, and the frequency is continuous at $\lambda=0$ although the boundary condition is not. For $l\geq2$ the next local term, of order $\epsilon^4$, precedes the boundary term.

Both coefficients can be evaluated in closed form. At a resonance of the family $A\in\{L,R\}$ the hypergeometric series terminates. We write $u_A$ for the other upper parameter evaluated at $\omega^{(0)}_A$, $\gamma_A$ for $\gamma$ there, and $\alpha_L'=-2im$, $\alpha_R'=-4im/\chi$ for the frequency derivatives. The connection formula and the Chu-Vandermonde sum give (Appendix~\ref{app:connection})
\begin{equation}
\frac{\mathcal A_{\rm N}}{\beta_\omega}=\frac{\chi^{2l+1}\,\Gamma(u_A)\,(\gamma_A-u_A)_n}{(-1)^n n!\,\alpha_A'\,\Gamma(2l+1)\,\Gamma(\gamma_A+n)} ,
\label{eq:Abeta}
\end{equation}
so that the boundary shift is
\begin{equation}
\delta\omega^{\rm bdry}_A=c_A\,\epsilon^{2l+1}\left[1+4i\,\epsilon\hw^{(0)}_A\ln\epsilon+\mathcal O(\epsilon)\right],
\label{eq:bdry}
\end{equation}
\begin{equation}
c_A=\frac{i\,\chi^{2l+1}\,\Gamma(u_A)\,(\gamma_A-u_A)_n\,\big(\hw^{(0)}_A\big)^{2l+1}}{(-1)^n n!\,\alpha_A'\,\Gamma(2l+1)\,\Gamma(\gamma_A+n)\,(2l-1)!!\,(2l+1)!!} .
\label{eq:cA}
\end{equation}
The local coefficient follows from variation of parameters. At a resonance the ingoing solution decays at infinity, the derivative of the radial operator is $\partial_\lambda\mathcal L=\omega^2[r^2+2mr+4m^2+a^2\mathcal C_{lk}]$, and for $l\geq1$ the integral of $R_{\rm in}^2\,\partial_\lambda\mathcal L$ converges. The term with $\mathcal C_{lk}$ is the contribution of the angular eigenvalue and must be kept. In the variable $z$ the integrand is a polynomial times powers of $z$ and $1-z$, and the result is a finite sum of Euler beta functions,
\begin{equation}
\omega^{\rm loc}_{A,1}=\frac{\big(\hw^{(0)}_A\big)^{2}\,\Gamma(u_A)\,(\gamma_A)_n\;\mathcal I_A}{(2l+1)(-1)^n n!\,\alpha_A'\,\Gamma(\gamma_A)\,\Gamma(2l+1)\,(\gamma_A-u_A)_n},
\label{eq:loc}
\end{equation}
\begin{equation}
\mathcal I_A=\sum_{j,j'=0}^{n}c_jc_{j'}\sum_{s=0}^{2}q_s\,B\big(j+j'+s+1-2i\sigma_{+},\,2l-1\big),
\label{eq:IA}
\end{equation}
with $c_j=(-n)_j(u_A)_j/[(\gamma_A)_j\,j!]$, $\sigma_+$ evaluated at the resonance, and the three numbers $q_s$ listed in Appendix~\ref{app:connection}. The frequency is then
\begin{equation}
\omega_A=\omega^{(0)}_A+\lambda\,\omega^{\rm loc}_{A,1}+\delta\omega^{\rm bdry}_A+\mathcal O(\lambda^2).
\label{eq:expansion}
\end{equation}
These expressions assume a simple resonance and a nonextremal background; the limits $\chi\to0$ and $\epsilon\to0$ need not commute.

Two cases fall outside Eq.~\eqref{eq:expansion}. For axisymmetric fields, $k=0$, the reflection symmetry $\omega\to-\omega^*$ keeps both families on the negative imaginary axis. For $\lambda>0$ that axis is the branch cut of the outgoing solution, which emanates from $\omega=0$ because of the irregular singular point, and a mode on it is defined only after a choice of sheet. This includes every monopole mode, for which in addition the integral \eqref{eq:IA} diverges. We therefore restrict the analysis to $k\neq0$. The second case is the $L$ family with $k\neq0$. Its seeds lie on the same axis, and the local coefficient moves them off it only at order $\lambda$, with a real part whose sign depends on $l$ and which vanishes for $n=0$, $l=2$. The formulas above apply, but the numerical verification near the axis is delicate, and we come back to it in Sec.~\ref{isec5}.

\section{Numerical method, benchmarks, and tests of the expansion}\label{isec4}

The radial equation \eqref{eq:radial} has two regular singular points and one irregular singular point for every $\lambda>0$, so it is of confluent Heun type along the whole family and Leaver's construction applies without change. We write
\begin{equation}
R=e^{i\epsilon\omega r}(r-r_-)^{-1+2im\epsilon\omega+i\sigma_+}(r-r_+)^{-i\sigma_+}\sum_{j\ge0}d_j\,z^j ,
\label{eq:leaver}
\end{equation}
which builds in the ingoing behavior at the horizon and the outgoing behavior \eqref{eq:Rinf} at infinity. Substitution into Eq.~\eqref{eq:radial} gives a three-term recurrence $\alpha_jd_{j+1}+\beta_jd_j+\gamma_jd_{j-1}=0$ whose coefficients are quadratic in $j$ and are listed in Appendix~\ref{app:rec}. The series converges at $z=1$ only for the minimal solution of the recurrence, and the QNM condition is the vanishing of the associated continued fraction, evaluated from a large index downward with the asymptotic ratio $d_{j+1}/d_j\simeq1-\sqrt{-2i\epsilon\omega(r_+-r_-)/j}$ as the starting value. The angular eigenvalue is obtained at each trial frequency by diagonalizing Eq.~\eqref{eq:ang} in a basis of associated Legendre functions and following the branch that starts at $l(l+1)$. Roots are found by secant iteration and continued in $\epsilon$ with an adaptive predictor-corrector step, which is reduced whenever the corrected root departs from a quadratic extrapolation of the branch. The truncation index is chosen from the asymptotic ratio and grows as $1/\epsilon$; it reaches a few times $10^5$ at the smallest $\epsilon$ used here.

Three benchmarks fix the accuracy before any new result is quoted. At $\lambda=1$ and $a=0$ the solver reproduces the Schwarzschild scalar frequencies for $l=1$, $m\omega=0.2929361-0.0976600\,i$, $0.2644487-0.3062574\,i$ and $0.2295393-0.5401334\,i$, to all digits shown. At $\lambda=1$ and $a\neq0$ we compared 12 Kerr scalar frequencies with $l=k\leq3$, overtone numbers up to five and spins between $0.3\,m$ and $0.9\,m$ with an independent implementation of Leaver's method in which the angular sector is solved spectrally; the largest difference is $2\times10^{-11}$. At $\lambda\to0$ the roots converge to Eqs.~\eqref{eq:wL} and \eqref{eq:wR}, and the rate of that convergence is the subject of the tests that follow.

\begin{figure*}[t]
\centering
\safeincludegraphics[width=0.92\textwidth]{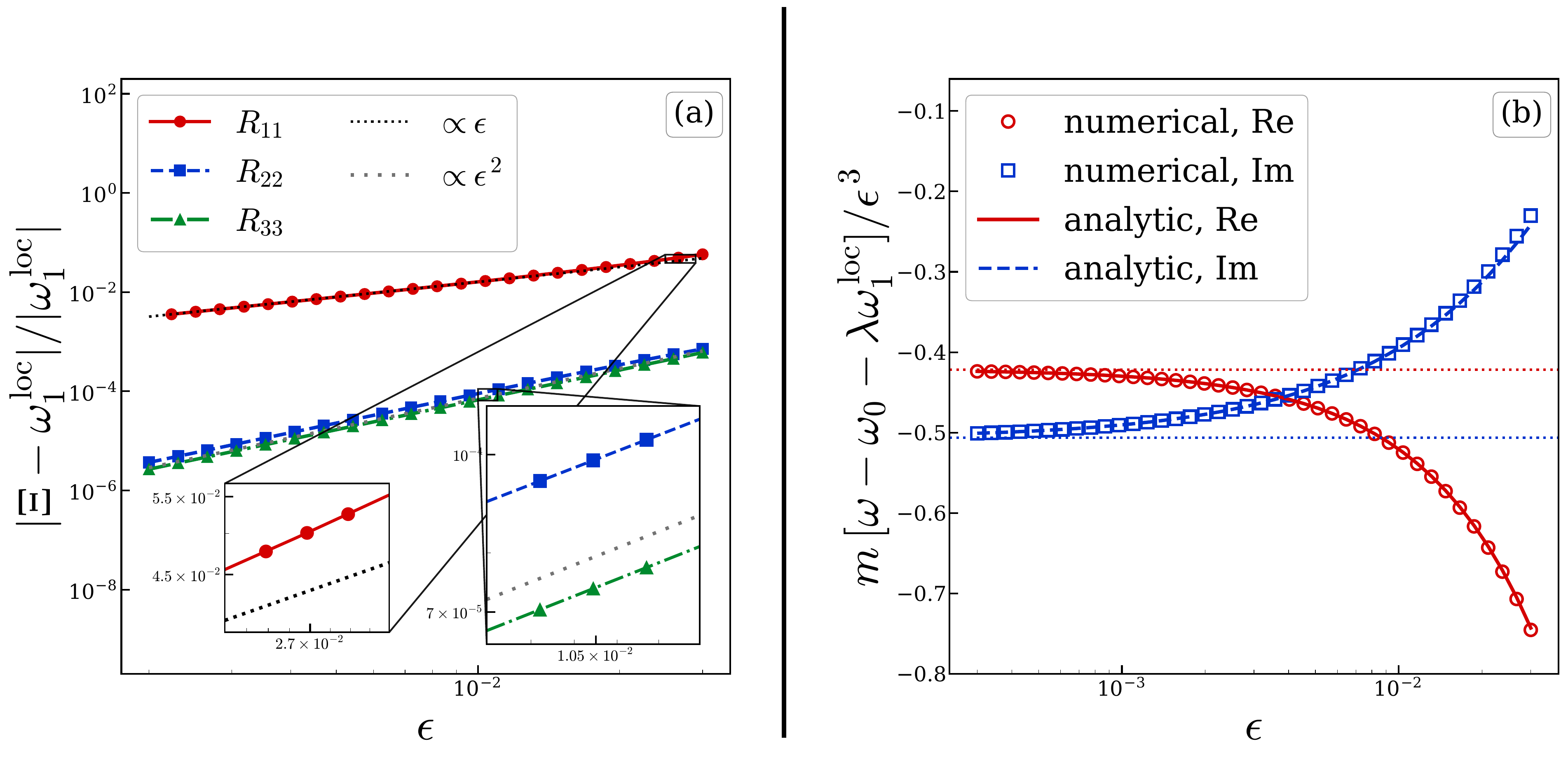}
\caption{Tests of the matched expansion at $a/m=0.6$. (a) Relative distance between the scaled displacement $\Xi$ and the closed-form local coefficient for $R_{11}$, $R_{22}$ and $R_{33}$. The $l=1$ mode approaches its limit linearly in $\epsilon$ because of the boundary term; the others approach it quadratically, and the two insets magnify $R_{11}$ against the linear guide near $\epsilon=2.7\times10^{-2}$ and the $R_{22}$ and $R_{33}$ curves near $\epsilon=1.05\times10^{-2}$. (b) Remainder of $R_{11}$ after subtraction of the local term, divided by $\epsilon^3$. Symbols are continued-fraction data. Horizontal dotted lines are the real and imaginary parts of the closed-form coefficient $c_R$ of Eq.~\eqref{eq:cA}; the curves labeled analytic add the logarithmic factor of Eq.~\eqref{eq:bdry} and one fitted term linear in $\epsilon$. The data converge to $c_R$ only logarithmically slowly, which is why a comparison at $\epsilon\sim10^{-2}$ alone would suggest a mismatch.}
\label{fig:small}
\end{figure*}

The local coefficient is isolated by the scaled displacement $\Xi(\epsilon)=[\omega(\epsilon)-\omega_0]/\epsilon^2$, which tends to $\omega^{\rm loc}_1$. Figure~\ref{fig:small}(a) shows the approach for the co-rotating $n=0$ modes of the $R$ family with $k=l$, denoted $R_{ll}$, at $a/m=0.6$. For $l=2$ and $l=3$ the remainder falls as $\epsilon^2$, the signature of the next local term. For $l=1$ it falls as $\epsilon$, as it must if the boundary term of order $\epsilon^3$ is present. Table~\ref{tab:loc} compares Eq.~\eqref{eq:loc} with the value extrapolated from 14 frequencies in the range $10^{-3}\leq\epsilon\leq1.2\times10^{-2}$, using the functional form dictated by Eq.~\eqref{eq:expansion}. The agreement is at the level of nine to ten significant figures for the $n=0$ modes with $l\geq2$ and of six for $l=1$, where the fit must also absorb the nonanalytic terms.

\begin{table}[t]
\caption{Local coefficient $m\,\omega^{\rm loc}_{1}$ of $R$-family modes at $a/m=0.6$: closed form \eqref{eq:loc} and relative deviation of the value extrapolated from the continued-fraction frequencies.}
\label{tab:loc}
\begin{ruledtabular}
\begin{tabular}{cccc}
$\hd{n}$ & $\hd{(l,k)}$ & $\hd{m\,\omega^{\rm loc}_1}$ \textbf{(closed form)} & \textbf{rel.\ dev.}\\
\hline
0 & $(1,1)$ & $0.3036160-0.2683136\,i$ & $2\times10^{-6}$\\
1 & $(1,1)$ & $2.1880320-1.3559040\,i$ & $3\times10^{-5}$\\
0 & $(2,2)$ & $0.3918292-0.4182879\,i$ & $6\times10^{-10}$\\
1 & $(2,2)$ & $0.6390930-0.4776389\,i$ & $4\times10^{-8}$\\
0 & $(2,1)$ & $0.2076453-0.4792254\,i$ & $6\times10^{-10}$\\
2 & $(2,1)$ & $1.1531045-1.7893369\,i$ & $3\times10^{-7}$\\
0 & $(3,3)$ & $0.5803886-0.5637968\,i$ & $5\times10^{-10}$\\
\end{tabular}
\end{ruledtabular}
\end{table}

The boundary coefficient can be tested for $l=1$, where it is the first correction beyond the local term. Figure~\ref{fig:small}(b) shows the quotient $[\omega-\omega_0-\lambda\omega^{\rm loc}_1]/\epsilon^3$ for $R_{11}$ over two decades in $\epsilon$. Equation~\eqref{eq:cA} gives $m\,c_R=-0.421632-0.506397\,i$. At $\epsilon=10^{-2}$ the quotient is $-0.521-0.394\,i$, which differs from that value by about a fifth of its modulus, and it drifts steadily as $\epsilon$ decreases. The drift is the logarithm of Eq.~\eqref{eq:bdry}. A least-squares fit of the 36 frequencies with $\epsilon\leq0.02$ to a constant, the terms $\epsilon\ln\epsilon$ and $\epsilon$, and their three second-order companions returns the constant $-0.42162-0.50640\,i$, which agrees with $c_R$ to five significant figures, and the coefficient $-0.726-2.135\,i$ of $\epsilon\ln\epsilon$, to be compared with the prediction $4i\hw_0c_R=-0.742-2.126\,i$. The closed-form boundary coefficient and its logarithmic factor are therefore both confirmed.

\section{Spectral flow to Kerr and the photon-sphere family}\label{isec5}

\begin{figure*}[t]
\centering
\safeincludegraphics[width=0.96\textwidth]{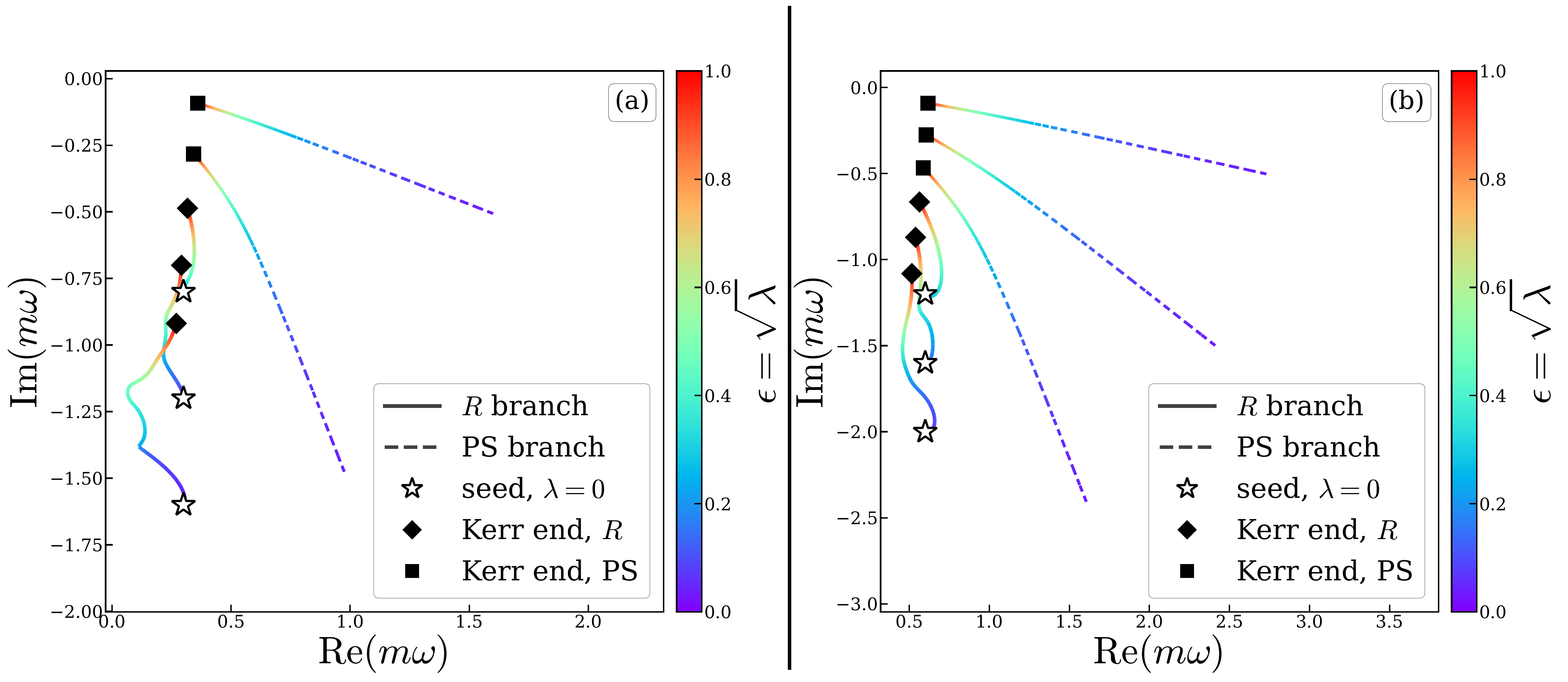}
\caption{Spectral flow in the complex frequency plane at $a/m=0.6$ for (a) $l=k=1$ and (b) $l=k=2$, with color encoding $\epsilon=\sqrt\lambda$. Solid curves are the $R$ branches with $n_{\rm sub}=0,1,2$, which leave the exact subtracted frequencies (stars) and end on Kerr overtones (diamonds). Dashed curves are the photon-sphere (PS) branches, followed backward from the least damped Kerr modes (squares) down to $\epsilon=0.035$; they leave the frame toward large $|\omega|$ as $\epsilon\to0$ and never approach a subtracted frequency. The Kerr fundamental mode belongs to the dashed set in both panels.}
\label{fig:flow}
\end{figure*}

With the small-$\lambda$ behavior under control we follow the modes over the whole interval. Figure~\ref{fig:flow} shows the result at $a/m=0.6$ for $l=k=1$ and $l=k=2$. The solid curves start at the subtracted seeds \eqref{eq:wR} with $n_{\rm sub}=0,1,2$ and end on Kerr frequencies. Each path stays in the lower half-plane, and each ends on an overtone: for $l=1$ the three branches reach the Kerr overtones $n_{\rm Kerr}=2,3,4$, and for $l=2$ they reach $n_{\rm Kerr}=3,4,5$. We assign $n_{\rm Kerr}$ by matching the endpoint to the Kerr overtone sequences followed continuously in the spin from their Schwarzschild values. Tracking the Kerr modes backward from $\lambda=1$ reproduces the same curves, so the correspondence is one to one and does not depend on the direction of the continuation.

Table~\ref{tab:end} lists the endpoints of the $n_{\rm sub}=0$ branches for three spins. The offset between the two labels is not a convention. The subtracted label counts the modes of one conformal tower, while the Kerr label counts all modes of given $(l,k)$ in order of damping, and the two lists do not contain the same modes.

\begin{table}[t]
\caption{Kerr endpoints of the $n_{\rm sub}=0$ branches $R_{ll}$. The label $n_{\rm Kerr}$ is the overtone number of the Kerr sequence on which the branch ends. All endpoints agree with the independent Kerr computation to better than $2\times10^{-11}$.}
\label{tab:end}
\begin{ruledtabular}
\begin{tabular}{cccc}
$\hd{a/m}$ & $\hd{l=k}$ & $\hd{n_{\rm Kerr}}$ & $\hd{m\,\omega_{\rm Kerr}}$\\
\hline
0.3 & 1 & 2 & $0.264775690-0.524194129\,i$\\
0.3 & 2 & 4 & $0.432509658-0.945078350\,i$\\
0.3 & 3 & 5 & $0.631873426-1.135675447\,i$\\
0.6 & 1 & 2 & $0.316845295-0.486711466\,i$\\
0.6 & 2 & 3 & $0.564190287-0.665083482\,i$\\
0.6 & 3 & 5 & $0.789151356-1.049005678\,i$\\
0.9 & 1 & 2 & $0.411435842-0.356969031\,i$\\
0.9 & 2 & 2 & $0.770429102-0.347204094\,i$\\
0.9 & 3 & 3 & $1.116938888-0.482219157\,i$\\
\end{tabular}
\end{ruledtabular}
\end{table}

The missing modes are the dashed curves of Fig.~\ref{fig:flow}. Followed backward from the Kerr fundamental mode and the lowest overtones, the frequencies do not approach any subtracted value. Their modulus grows without bound as $\lambda\to0$. The origin of this second family is visible in the radial equation at large radius and large frequency. There the pole terms of Eq.~\eqref{eq:radial} combine to $8m^3\omega^2/r$, and the equation reads
\begin{equation}
\frac{\dd}{\dd r}\left(r^2\frac{\dd R}{\dd r}\right)+\left[\omega^2\left(\lambda r^2+\frac{8m^3}{r}\right)-l(l+1)\right]R\simeq0 .
\label{eq:farps}
\end{equation}
The bracket is the large-radius form of $\omega^2\Delta_\lambda/r^2-l(l+1)$. The function $\lambda r^2+8m^3/r$ has a minimum, shown in Fig.~\ref{fig:scales}(b), at
\begin{equation}
r_{\rm ps}=m\left(\frac{4}{\lambda}\right)^{1/3},
\label{eq:rps}
\end{equation}
where it takes the value $3(16\lambda)^{1/3}m^2$. This minimum is an unstable circular null orbit of the interpolating geometry. In the subtracted geometry the function decreases monotonically and no such orbit exists at finite radius; for $\lambda>0$ the growth of the Kerr term creates one, and it recedes to infinity as $\lambda^{-1/3}$ when the deformation is switched off.

The resonances of this photon sphere follow from the rescaling $r=m\lambda^{-1/3}y$, $\omega=\lambda^{-1/6}W/m$, which removes $\lambda$ from Eq.~\eqref{eq:farps}:
\begin{equation}
\frac{\dd}{\dd y}\left(y^2\frac{\dd R}{\dd y}\right)+\left[W^2\left(y^2+\frac{8}{y}\right)-l(l+1)\right]R=0 .
\label{eq:universal}
\end{equation}
The terms dropped are suppressed by $\lambda^{1/6}$ or more. Equation~\eqref{eq:universal} contains neither the spin nor the azimuthal number. Its QNMs, defined by an outgoing wave at large $y$ and a wave falling toward small $y$, are pure numbers $W_{nl}$, and the photon-sphere family obeys
\begin{equation}
\omega^{\rm ps}_{nl}=\frac{W_{nl}}{m}\,\lambda^{-1/6}\left[1+\mathcal O\big(\lambda^{1/6}\big)\right].
\label{eq:pslaw}
\end{equation}
A WKB expansion around the minimum gives the eikonal estimate
\begin{equation}
W_{nl}\simeq\frac{l+\tfrac12-i\big(n+\tfrac12\big)}{\sqrt3\,(16)^{1/6}} ,
\label{eq:eikonal}
\end{equation}
in which the real and imaginary parts share one prefactor because the orbital frequency and the Lyapunov exponent of the orbit coincide.

\begin{figure*}[t]
\centering
\safeincludegraphics[width=0.92\textwidth]{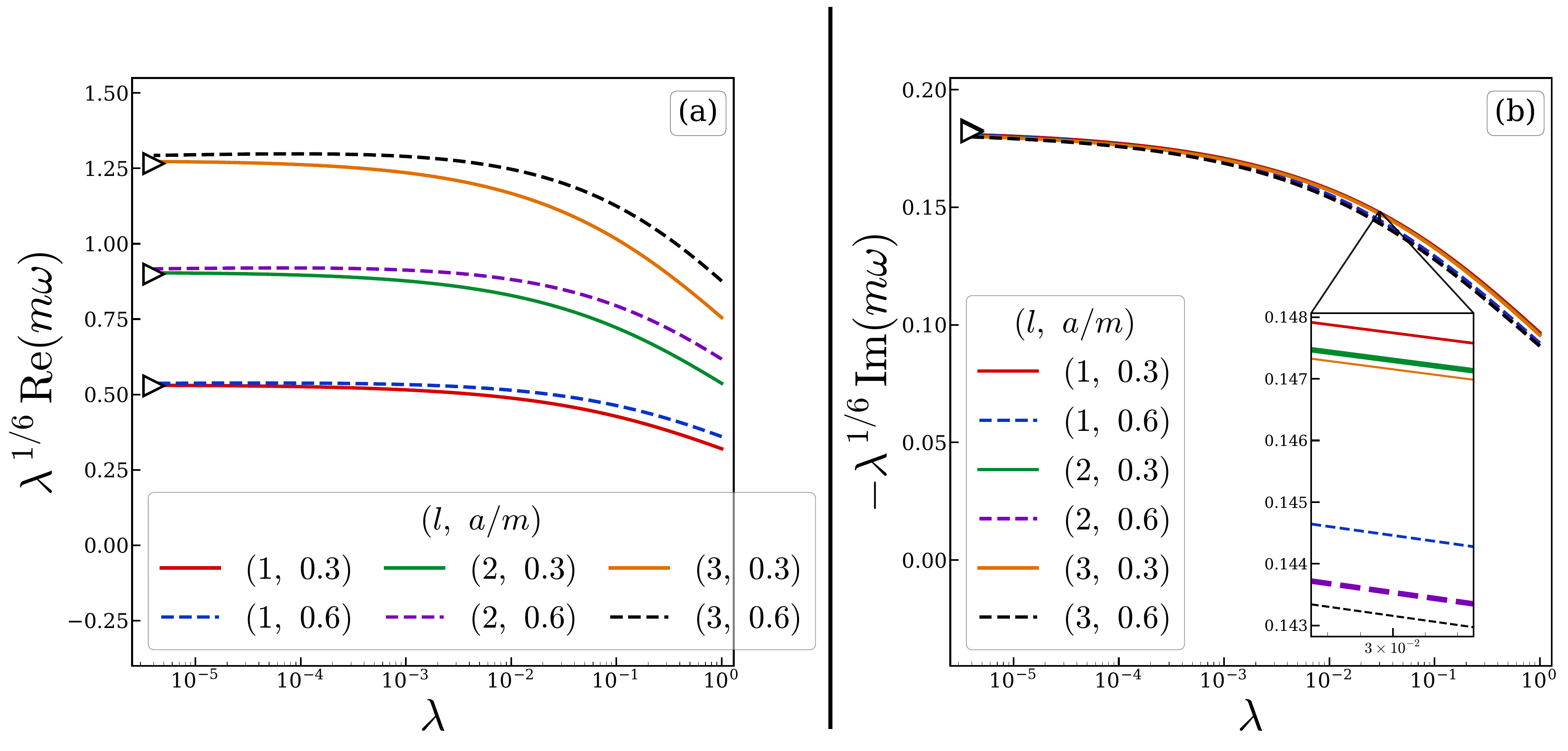}
\caption{Photon-sphere family: (a) real part and (b) minus the imaginary part of $\lambda^{1/6}m\omega$ for the branches that end on the Kerr fundamental modes with $l=k=1,2,3$, at $a/m=0.3$ (solid) and $a/m=0.6$ (dashed); the legend lists the pairs $(l,a/m)$. Open triangles at the left edge are the constants $W_{0l}$ obtained independently from the universal equation \eqref{eq:universal}. Curves of different spin merge as $\lambda\to0$, and the damping constant is nearly the same for the three multipoles; the inset of panel (b) magnifies the interval $2.95\times10^{-2}\leq\lambda\leq3.05\times10^{-2}$, where the six curves separate into two groups by spin and, within each group, by multipole.}
\label{fig:ps}
\end{figure*}

Figure~\ref{fig:ps} tests the scaling law. The combination $\lambda^{1/6}m\omega$, computed with the full continued fraction along the branches that end on the Kerr fundamental modes, tends to a constant, and the constants for $a/m=0.3$ and $a/m=0.6$ agree. We obtained the same constants by a second route that does not use the continued fraction: direct integration of Eq.~\eqref{eq:universal} along rotated contours in the complex $y$ plane, on which the ingoing and outgoing solutions are oscillatory, with a Wronskian matching condition at the photon sphere. Table~\ref{tab:W} collects the values. The two determinations agree to three significant figures, limited by the extrapolation in $\lambda^{1/6}$ of the continued-fraction data, and the eikonal formula reproduces the damping to the same accuracy.

\begin{table}[t]
\caption{Universal constants $W_{0l}$ of the photon-sphere family: contour integration of Eq.~\eqref{eq:universal}, extrapolation of continued-fraction frequencies to $\lambda\to0$ (identical for $a/m=0.3$ and $0.6$ to the digits shown), and the eikonal estimate \eqref{eq:eikonal}.}
\label{tab:W}
\begin{ruledtabular}
\begin{tabular}{cccc}
$\hd{l}$ & \textbf{contour integration} & \textbf{extrapolation} & \textbf{eikonal}\\
\hline
1 & $0.5286-0.1829\,i$ & $0.528-0.183\,i$ & $0.5456-0.1819\,i$\\
2 & $0.8991-0.1821\,i$ & $0.898-0.182\,i$ & $0.9093-0.1819\,i$\\
3 & $1.2658-0.1821\,i$ & $1.264-0.182\,i$ & $1.2730-0.1819\,i$\\
\end{tabular}
\end{ruledtabular}
\end{table}

The picture that emerges is the following. The Kerr spectrum of given $(l,k)$ with positive real part is the union of two sets. One descends from the conformal tower \eqref{eq:wR}, whose modes live in the throat region and keep finite frequencies when the asymptotically flat region is removed. The other consists of the resonances of the photon sphere, which is a feature of the asymptotically flat region and leaves the spectrum, toward infinite Killing frequency, in the subtracted limit. In the asymptotically normalized time the photon-sphere frequencies scale as $\lambda^{1/12}$ and the conformal ones as $\lambda^{1/4}$; both vanish, but at different rates. At $a/m=0.6$ the two least damped Kerr modes for $l=1$ and the three least damped for $l=2$ are photon-sphere modes. The Kerr fundamental mode is a photon-sphere mode in every case we examined.

A partial check of the $L$ family completes the survey. For $l=k=1$ and $n=0$ the local coefficient has a negative real part, and the branch leaves the imaginary axis toward negative real frequencies. We followed it to $\lambda=1$ at $a/m=0.3$ and $0.6$. It ends at $m\omega=-0.203684-0.546296\,i$ and $-0.183147-0.546463\,i$, which are the images under $\omega\to-\omega^*$ of the counter-rotating Kerr overtone $n=2$ with $(l,k)=(1,-1)$, to better than $3\times10^{-10}$. In this example the left-moving tower therefore supplies counter-rotating Kerr overtones. The other $L$ branches we tried stay close to the negative imaginary axis over a range of $\lambda$ in which the continued fraction loses its minimal solution, and their endpoints remain to be determined.

\section{Exceptional points in the plane of spin and deformation}\label{isec6}

Table~\ref{tab:end} contains more information than a list of endpoints. For $l=k=2$ the $n_{\rm sub}=0$ branch ends on the Kerr overtone 4 at $a/m=0.3$, on 3 at $0.6$ and on 2 at $0.9$. The Kerr sequences are continuous in the spin, and so are the roots of the characteristic function $\mathcal D(\omega;a,\lambda)$ of the continued fraction. A branch followed along $\lambda$ can change its endpoint as the spin varies only if, somewhere in the strip swept by the paths, it collides with the branch that takes over its former endpoint. The change of label therefore implies a double root,
\begin{equation}
\mathcal D(\omega_\star;a_\star,\lambda_\star)=0,\qquad \partial_\omega\mathcal D(\omega_\star;a_\star,\lambda_\star)=0 ,
\label{eq:EP}
\end{equation}
at real $a_\star$ and $\lambda_\star$. Equations~\eqref{eq:EP} are two complex conditions on one complex and two real unknowns, so their solutions are isolated points of the $(a,\lambda)$ plane. At such a point the two mode functions coincide as well, since the radial problem has a single ingoing solution: the double root is an exceptional point in the sense used for non-Hermitian operators \cite{Cavalcante:2024kmz,Motohashi:2024fwt,Macedo:2025ext}.

\begin{figure*}[t]
\centering
\safeincludegraphics[width=0.96\textwidth]{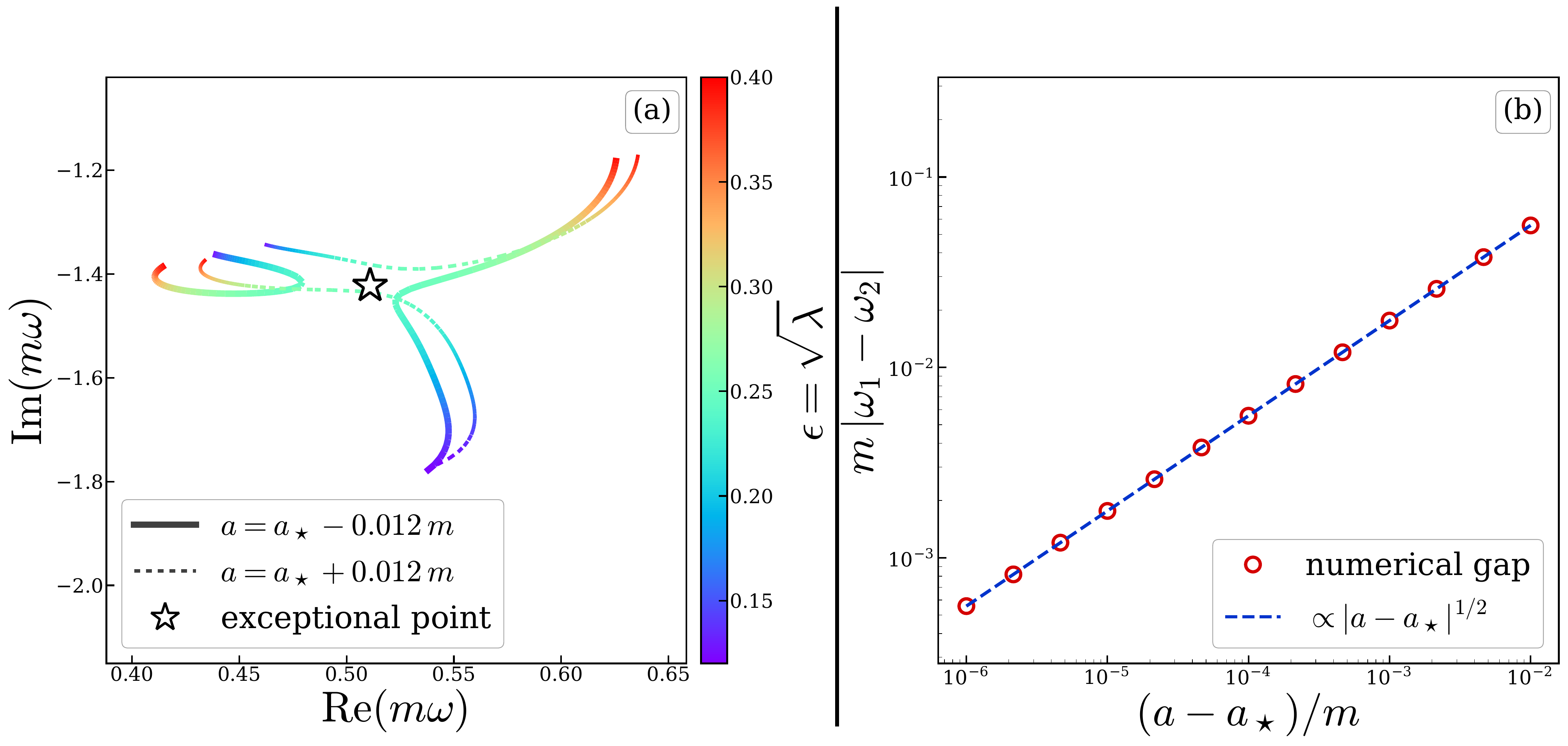}
\caption{Exceptional point of the $l=k=2$ spectrum at $a_\star/m=0.44406$, $\lambda_\star=0.06180$. (a) Paths of the two branches in the frequency plane for spins just below (solid) and just above (dashed) $a_\star$, with color encoding $\epsilon$ in the interval $0.12\leq\epsilon\leq0.40$. Below $a_\star$ the branches pass each other on one side of the exceptional point (star); above it they pass on the other side and exchange their continuations. (b) Distance between the two roots at $\lambda=\lambda_\star$ as a function of the spin offset, compared with the square-root law that characterizes a second-order branch point.}
\label{fig:ep}
\end{figure*}

We located the exceptional points in two steps. A bisection in the spin brackets the value at which the endpoint label of a branch changes, and the two branches involved are followed until their separation is smallest. A Newton iteration in the four real variables $({\rm Re}\,\omega,{\rm Im}\,\omega,a,\lambda)$ then solves Eq.~\eqref{eq:EP}, with the frequency derivative taken by centered differences in two orthogonal directions of the complex plane. Doubling the truncation index changes the solutions by less than $10^{-10}$. Table~\ref{tab:ep} lists the exceptional points met by the $n_{\rm sub}=0$ branches with $k=l\leq3$, together with two further examples.

\begin{table}[t]
\caption{Exceptional points of the interpolating family. The branch $R$ with the listed $(l,k)$ and $n_{\rm sub}$ ends on the Kerr overtone given before the arrow for $a<a_\star$ and on the one after it for $a>a_\star$.}
\label{tab:ep}
\begin{ruledtabular}
\begin{tabular}{cccccc}
$\hd{(l,k)}$ & $\hd{n_{\rm sub}}$ & $\hd{n_{\rm Kerr}}$ & $\hd{a_\star/m}$ & $\hd{\lambda_\star}$ & $\hd{m\,\omega_\star}$\\
\hline
$(1,1)$ & 0 & $2\to1$ & 0.92812 & 0.18983 & $0.52031-0.38435\,i$\\
$(2,2)$ & 0 & $4\to3$ & 0.44406 & 0.06180 & $0.51095-1.42256\,i$\\
$(2,2)$ & 0 & $3\to2$ & 0.88627 & 0.13404 & $0.96797-0.71111\,i$\\
$(2,2)$ & 1 & $4\to3$ & 0.93313 & 0.11433 & $0.99945-0.73354\,i$\\
$(2,1)$ & 0 & $4\to3$ & 0.86568 & 0.36067 & $0.54107-0.81754\,i$\\
$(3,3)$ & 0 & $6\to5$ & 0.23967 & 0.08355 & $0.42374-2.07177\,i$\\
$(3,3)$ & 0 & $5\to4$ & 0.62632 & 0.08647 & $1.03668-1.63980\,i$\\
$(3,3)$ & 0 & $4\to3$ & 0.86668 & 0.12444 & $1.40651-1.01462\,i$\\
$(3,3)$ & 0 & $3\to2$ & 0.96828 & 0.22447 & $1.52153-0.46254\,i$\\
\end{tabular}
\end{ruledtabular}
\end{table}

Two properties distinguish an exceptional point from a near miss, and we verified both. Close to the point the two roots behave as $\omega_\star\pm\mathcal C\sqrt{a-a_\star}$. Figure~\ref{fig:ep}(b) shows the separation at fixed $\lambda_\star$ for the first $l=k=2$ entry of Table~\ref{tab:ep} over four decades of the offset; a fit gives the exponent $0.5000$, and the same value is found for the $l=k=1$ point. The second property is the monodromy. Following one root around a circle of radius $0.01$ in the $(a/m,\epsilon)$ plane centered on the exceptional point returns the other root after one turn and the original root after two. Figure~\ref{fig:ep}(a) shows how this exchange appears in practice: for a spin slightly below $a_\star$ and slightly above it, the paths of the two branches approach the same region of the frequency plane and leave it with their continuations interchanged.

\begin{figure*}[t]
\centering
\safeincludegraphics[width=0.92\textwidth]{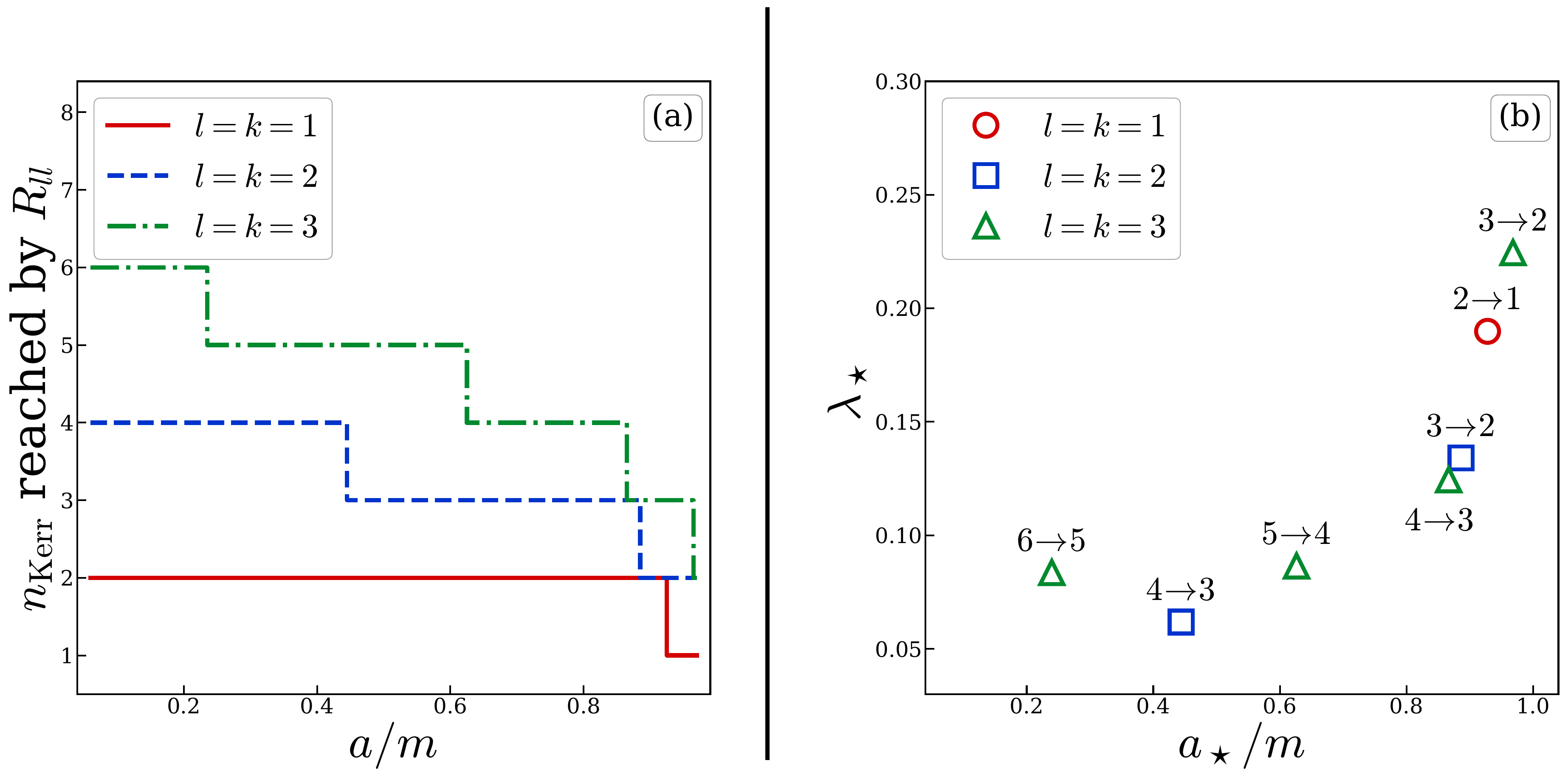}
\caption{(a) Kerr overtone number reached by the $n_{\rm sub}=0$ branch $R_{ll}$ as a function of the spin. Each downward step is the crossing of an exceptional point. (b) Positions of those exceptional points in the plane of spin and deformation parameter, labeled by the change of $n_{\rm Kerr}$. All of them lie at small $\lambda$, in the region where the photon-sphere branches descend through the conformal tower.}
\label{fig:map}
\end{figure*}

The partner of the $R$ branch at each of these points is a photon-sphere branch. Figure~\ref{fig:map}(a) displays the consequence: the Kerr overtone number reached by $R_{ll}$ is a staircase in the spin, and each step removes one photon-sphere mode from the set of Kerr modes that are less damped than the endpoint of the conformal branch. The mechanism is simple. The damping of the conformal modes is proportional to $\kappa_+$ and decreases with the spin, while the photon-sphere modes come down from large damping as $\lambda$ grows, at a rate that depends weakly on the spin. Raising the spin moves the conformal tower up through the photon-sphere family, one exceptional point at a time. Figure~\ref{fig:map}(b) shows that the points lie at $\lambda_\star<0.23$ for $k=l$, where the photon-sphere frequencies are still of the order of the subtracted ones. At $a/m=0.6$ the nearest exceptional point of the modes in Fig.~\ref{fig:flow} is far away in spin, and the paths show no sign of the exchange. A scan at a single spin therefore says little about the presence of exceptional points; the endpoint labels across spins do.

These exceptional points are a property of the auxiliary family and not of Kerr, since they sit at $\lambda_\star<1$. They are nevertheless relevant to the Kerr spectrum in one respect: they decide which Kerr overtone inherits the analytic structure of a given conformal mode. They also add a geometric two-parameter example to the cases in which avoided crossings and resonant excitation of QNMs have been found by adding a mass, a charge or a cosmological constant \cite{Cavalcante:2024kmz,Dias:2022oqm,Davey:2023fin,Kubota:2026psk}.

\section{Universal and family-dependent content}\label{isec7}

The interpolation \eqref{eq:Dlam} is one choice among many, and it is useful to state which results depend on it. Any separable family with the same endpoints and a warp factor that turns on a term $\lambda r^4$ at large radius can differ from Eq.~\eqref{eq:Dlam} only in the polynomial that multiplies $\lambda\omega^2$ in the radial equation at subleading orders in $r$, and in the way $\lambda$ is parametrized. In the expansion
\begin{equation}
\omega=\underbrace{\omega^{(0)}_A}_{\rm endpoint}+\underbrace{\lambda\,\omega^{\rm loc}_{A,1}}_{\rm family}+\underbrace{c_A\,\epsilon^{2l+1}\left[1+4i\epsilon\hw^{(0)}_A\ln\epsilon\right]}_{\rm asymptotics}+\cdots
\label{eq:split}
\end{equation}
the three pieces have different status. The seed is fixed by the subtracted geometry. The boundary term depends on the family only through the leading far-zone data, the coefficient of $r^4$ and the Coulomb coefficient $4m$, and on the near zone only through the subtracted connection coefficients; its power, its phase and its logarithm are those of any wave that must tunnel through a centrifugal barrier into an asymptotically flat region with a mass. The local coefficient is the only term at this order that knows the detailed form of $\mathcal Q$. It should be read as a property of the path, not of the endpoints.

The same division holds globally. The existence of a photon-sphere family with the $\lambda^{-1/6}$ law, and the constants $W_{nl}$, follow from the competition between the terms $8m^3r$ and $\lambda r^4$ of the warp factor and are independent of the spin and of the subleading structure. The statement that the Kerr fundamental mode is not continuously connected to the conformal tower rests on this family and is in that sense insensitive to the path. The positions of the exceptional points in Table~\ref{tab:ep}, in contrast, are specific to Eq.~\eqref{eq:Dlam}. A different path would move them, and the staircase of Fig.~\ref{fig:map}(a) with them, although the argument that a change of endpoint label requires a double root applies to any two-parameter family.

This perspective also clarifies the relation to the spectral instability of QNMs \cite{Jaramillo:2020tuu,Cheung:2021bol,Cardoso:2024mrw}. A small bump placed far from a black hole can displace the fundamental mode by an amount unrelated to its size. The present deformation is the opposite extreme, a change of the far region that is not small at all, and yet the conformal modes with $l\geq1$ move continuously, by an amount of order $\lambda$, with the effect of the new boundary condition suppressed by the barrier factor. What the far region does instead is to add modes: the photon-sphere family enters from infinite frequency. Continuity of individual branches and a discontinuous change of the mode content coexist.

\section{Conclusion}\label{isec8}

We have joined subtracted Kerr to Kerr by a family of stationary metrics that is linear in the warp factor and keeps the massless scalar equation separable, and we have followed the scalar quasinormal spectrum along it. The identity $\Delta_{\rm K}-\Delta_{\rm sub}=G\mathcal Q$ with a separable $\mathcal Q$ is what makes the construction possible. Along the family the radial equation changes from hypergeometric to confluent Heun type, and the passage is singular at the subtracted end because infinity becomes an irregular singular point as soon as the deformation is switched on.

The singular limit is under analytic control. A matched expansion gives the frequency shift as a local term of order $\lambda$, expressed through a finite sum of beta functions, and a boundary term of order $\lambda^{l+1/2}$ whose coefficient is a ratio of gamma functions and which carries the factor $1+4i\epsilon\hw\ln\epsilon$ inherited from the Coulomb tail. The logarithm explains why the boundary coefficient appears to be off by a fifth when it is read from data at $\epsilon\sim10^{-2}$, and once it is included the numerical and analytic values agree.

The global structure of the flow is the main outcome. The co-rotating modes of the right-moving conformal tower end on Kerr overtones with an offset that depends on the spin, and the Kerr modes below the offset, the fundamental mode among them, form a separate family tied to a photon sphere that exists only for $\lambda>0$. Its frequencies follow the law $\omega\propto\lambda^{-1/6}$ with constants that depend on neither the spin nor the azimuthal number. The offset changes by one at exceptional points in the plane of spin and deformation parameter, nine of which we have located, and the labeling of Kerr overtones by conformal quantum numbers is therefore a piecewise statement, valid between consecutive exceptional points.

The checks behind these statements, and their limits, are as follows. The solver reproduces the Schwarzschild scalar frequencies at zero spin, the exact subtracted spectrum at $\lambda=0$, and the Kerr frequencies of an independent implementation with differences below $2\times10^{-11}$. The closed-form local coefficients agree with the numerical ones to between six and ten significant figures, the boundary coefficient of the $l=1$ mode to five, and the photon-sphere constants obtained from the full problem and from the universal equation to three. The field is a neutral massless scalar on nonextremal backgrounds, treated as a test field; the intermediate metrics are auxiliary and are not claimed to solve field equations; axisymmetric modes, which lie on the branch cut, and most of the left-moving tower are outside the present analysis; and no statement about observable ringdown signals is implied by a scalar computation in an auxiliary family.

In the near future, we plan to complete the map for the left-moving tower with a method that remains stable near the negative imaginary axis, such as a hyperboloidal spectral discretization, and to settle the sheet structure of the axisymmetric modes. In our next task agenda are also the excitation factors along the flow, which are available in closed form at the subtracted end and are expected to grow near the exceptional points of Table~\ref{tab:ep}, the pseudospectrum of the family as a measure of how the photon-sphere modes enter, and the extension of the factorization \eqref{eq:Q} to the charged subtracted geometries and to fields with spin, where separability must be established anew. A further question is whether an interpolation with the same far-zone data can be realized by solutions of a supergravity theory, which would turn the deformation parameter into a physical modulus.

\begin{acknowledgments}
\.{I}.~S. is grateful to EMU, T\"{U}B\.{I}TAK, ANKOS and SCOAP3 for support and acknowledges the networking support of COST Actions CA18108, CA22113, CA21106, CA23130, CA23115, and CA21136.
\end{acknowledgments}

\section*{Data availability}
No external data were used in this work. The computational worksheets that produce the tables and figures are available from the corresponding author upon reasonable request.

\appendix

\section{Algebraic identities of the separation}\label{app:algebra}

Since $4m^2\Sigma=4m^2r^2+4m^2a^2\cos^2\theta$, one has $\Sigma^2-4m^2(2mr-a^2\cos^2\theta)=(\Sigma^2-4m^2r^2)+4m^2(\Sigma-2mr)=(\Sigma-2mr)(\Sigma+2mr+4m^2)$, which is Eq.~\eqref{eq:Q}. The $(t,\phi)$ block of the metric \eqref{eq:ansatz} has determinant $-X\sin^2\theta$ for every $\Delta$, and $\det g=-\Delta\sin^2\theta$. With $\Phi=e^{-i\omega t+ik\phi}\Psi(r,\theta)$ the wave equation multiplied by $\sqrt\Delta$ is
\begin{align}
&\partial_r(X\partial_r\Psi)+\frac1{\sin\theta}\partial_\theta(\sin\theta\,\partial_\theta\Psi)\nonumber\\
&\quad+\left[\frac{\omega^2\Delta}{G}-\frac{G\,(k+\omega\mathcal A_\phi)^2}{X\sin^2\theta}\right]\Psi=0 .
\label{eq:KG}
\end{align}
For Kerr the bracket equals $K^2/X-(k-a\omega\sin^2\theta)^2/\sin^2\theta$ with $K=(r^2+a^2)\omega-ak$. Writing $\Delta_\lambda=\Delta_{\rm K}-(1-\lambda)G\mathcal Q$ subtracts $(1-\lambda)\omega^2\mathcal Q$, in which the factor $G$ has canceled, and the bracket becomes the sum of
\begin{align}
\mathcal U_r&=\frac{K^2}{X}-a^2\omega^2+2ak\omega-(1-\lambda)\omega^2\left(r^2+2mr+4m^2\right),\nonumber\\
\mathcal U_\theta&=\lambda a^2\omega^2\cos^2\theta-\frac{k^2}{\sin^2\theta}.
\end{align}
The stationary-limit surface $G=0$ is a regular point of the operator. Finally, for all $r$,
\begin{align}
&\frac{K^2}{X}-a^2\omega^2+2ak\omega-\omega^2\left(r^2+2mr+4m^2\right)\nonumber\\
&\quad=\frac{K_+^2}{(r_+-r_-)(r-r_+)}-\frac{K_-^2}{(r_+-r_-)(r-r_-)},
\end{align}
which leads to Eq.~\eqref{eq:radial}. The relations $\sigma_+-\sigma_-=2m\omega$ and $\sigma_++\sigma_-=(4m^2\omega-2ak)/(r_+-r_-)$ give the parameters \eqref{eq:hyp}. All identities of this appendix were verified by computer algebra.

\section{Connection data and the local shift}\label{app:connection}

At large $x$ one has $1-z\simeq\chi/x$. The connection formula of the hypergeometric function at $z=1$ gives the coefficient of $x^{l}$ in $R_{\rm in}$ as $\chi^{-l}\Gamma(\gamma)\Gamma(2l+1)/[\Gamma(\alpha_L)\Gamma(\alpha_R)]$. Near $\alpha_A=-n$ one has $1/\Gamma(\alpha_A)\simeq(-1)^nn!\,\alpha_A'\,\delta\omega$, hence
\begin{equation}
\beta_\omega=\chi^{-l}\,\frac{\Gamma(\gamma_A)\Gamma(2l+1)(-1)^nn!\,\alpha_A'}{\Gamma(u_A)} .
\end{equation}
At the resonance the series terminates into the polynomial $P_n(z)={}_2F_1(-n,u_A;\gamma_A;z)$, and the Chu-Vandermonde identity $P_n(1)=(\gamma_A-u_A)_n/(\gamma_A)_n$ gives $\mathcal A_{\rm N}=\chi^{l+1}P_n(1)$. The ratio of the two is Eq.~\eqref{eq:Abeta}.

For the local shift let $R_*$ be the second subtracted solution, normalized to unit coefficient of $x^{l}$. Its Wronskian with the resonant solution, $X(R_{\rm in}R_*'-R_*R_{\rm in}')$, equals $m(2l+1)\mathcal A_{\rm N}$. First-order variation of parameters gives the induced coefficient of $x^{l}$ as minus the integral of $R_{\rm in}^2\,\partial_\lambda\mathcal L$ over the exterior divided by that Wronskian. With $r=r_-+(r_+-r_-)/(1-z)$ the integrand becomes $z^{-2i\sigma_+}(1-z)^{2l-2}P_n^2(z)\,(q_0+q_1z+q_2z^2)$, where, with $x_\pm=r_\pm/m$ and $\bar c=4+\bar a^2\mathcal C_{lk}$,
\begin{align}
q_0&=x_+^2+2x_++\bar c,\qquad q_2=x_-^2+2x_-+\bar c,\nonumber\\
q_1&=-2x_+x_--2(x_++x_-)-2\bar c .
\end{align}
The integral over $0\le z\le1$ is a sum of beta functions, defined by analytic continuation at the horizon end, and division by $\beta_\omega$ gives Eq.~\eqref{eq:loc}. For $l=0$ the exponent $2l-2$ makes the integral diverge at $z=1$.

\section{Far zone, Hankel ratio, and the logarithm}\label{app:far}

In terms of $s=r-m$ one has $X=s^2-(r_+-r_-)^2/4$ and $r^2+2mr+4m^2=s^2+4ms+7m^2$, and the pole terms of Eq.~\eqref{eq:radial} combine at large radius into $c_1/s$ with $c_1=2m\omega(4m^2\omega-2ak)$. With $\sigma=\epsilon s/m$ and $R=u/\sigma$ the radial equation becomes
\begin{equation}
\frac{\dd^2u}{\dd\sigma^2}+\left[\hw^2+\epsilon\left(\frac{4\hw^2}{\sigma}+\frac{c_1}{m\,\sigma^3}\right)-\frac{l(l+1)}{\sigma^2}\right]u=\mathcal O(\epsilon^2) .
\label{eq:coulomb}
\end{equation}
At order $\epsilon^0$ the outgoing solution is $\sigma\,h_l^{(1)}(\hw\sigma)$. From $j_l(y)\simeq y^l/(2l+1)!!$ and $y_l(y)\simeq-(2l-1)!!\,y^{-l-1}$ the ratio of the coefficients of $x^{l}$ and $x^{-l-1}$ is the leading term of Eq.~\eqref{eq:Rout}. The large-$\sigma$ phase of Eq.~\eqref{eq:coulomb} is $\hw\sigma+2\epsilon\hw\ln\sigma$, which is the behavior \eqref{eq:Rinf}.

At order $\epsilon$ the term $4\hw^2/\sigma$ is a Coulomb potential with Sommerfeld parameter $\eta=-2\epsilon\hw$. Solving Eq.~\eqref{eq:coulomb} by a Frobenius series that starts from the irregular power $\sigma^{-l}$, one meets a resonance at the regular power $\sigma^{l+1}$, which forces a term $b_l\,\sigma^{l+1}\ln\sigma$. The recursion gives
\begin{equation}
b_l=-\frac{4\,\epsilon\,\hw^{2l+2}}{(2l-1)!!\,(2l+1)!!},
\end{equation}
that is, $4i\epsilon\hw$ times the leading ratio, for $l=1,2,3$; the contributions of the term $c_1/\sigma^3$ to $b_l$ cancel identically. This agrees with the logarithmic term $2\eta\,F_l\ln(2y)$ of the irregular Coulomb function. In the overlap region $\ln\sigma=\ln\epsilon+\ln x$. The part $\ln x$ matches a logarithm of the near-zone solution at the same order, and the part $\ln\epsilon$ is the factor displayed in Eqs.~\eqref{eq:Rout} and \eqref{eq:bdry}.

\section{Recurrence coefficients}\label{app:rec}

In units $m=1$, with $D=r_+-r_-$ and $q=\epsilon\omega$, the series \eqref{eq:leaver} satisfies
\begin{equation}
z(1-z)^2\frac{\dd^2f}{\dd z^2}+\left(p_0+p_1z+p_2z^2\right)\frac{\dd f}{\dd z}+\left(s_0+s_1z\right)f=0,
\end{equation}
where $f=\sum_jd_jz^j$ and
\begin{align}
p_0&=1-\frac{2i}{D}\left[(D+2)\omega-ak\right],\nonumber\\
p_1&=-4+\frac{2i}{D}\left[(2D+4)\omega+(D^2+2D)q-2ak\right],\nonumber\\
p_2&=3-\frac{2i}{D}\left[(D+2)\omega+2Dq-ak\right],\nonumber\\
s_1&=-\frac{1}{D}\,(2\omega+2q+i)\,(4\omega+2Dq+iD-2ak),\nonumber\\
s_0&=-\Lambda_{lk}-1+\frac{q^2}{4}\left(D^2+8D+28\right)+2\omega q\,(D+4)\nonumber\\
&\quad+iq\,(D+2)+2i\omega-2akq+\frac{8\omega^2+8\omega q+4i\omega}{D}\nonumber\\
&\quad-\frac{2ak\,(2\omega+2q+i)}{D}.
\end{align}
The recurrence coefficients are $\alpha_j=(j+1)(j+p_0)$, $\beta_j=-2j(j-1)+p_1j+s_0$ and $\gamma_j=(j-1)(j-2)+p_2(j-1)+s_1$. At $\lambda=1$ they reduce to those of the Kerr scalar problem.

\bibliographystyle{apsrev4-2}
\IfFileExists{ref.bib}{\bibliography{ref}}{\section*{References}\noindent\textit{Bibliography database ref.bib was not supplied. Restore it to resolve citations.}}

\end{document}